\documentclass[11pt,a4paper]{article}
\usepackage[margin=24mm]{geometry}
\usepackage{mathrsfs}
\usepackage{amsmath,amssymb,amsthm}
\usepackage[numbers,sort&compress]{natbib}
\usepackage[hidelinks]{hyperref}

\DeclareMathOperator{\tr}{tr}
\newcommand{\R}{\mathbb R}
\newcommand{\C}{\mathbb C}
\newcommand{\ii}{\mathrm i}
\newcommand{\sep}{\mathrm{Sep}}
\newcommand{\rad}{\mathcal I}
\newcommand{\ket}[1]{|#1\rangle}
\newcommand{\bra}[1]{\langle #1|}
\newcommand{\av}[1]{\langle #1\rangle}
\newcommand{\dd}{\mathrm d}
\theoremstyle{definition}
\newtheorem{thm}{Theorem}
\allowdisplaybreaks
\begin{document}
\title{Moment nullity and isomoment states in continuous-variable quantum systems}
\author{Shan Ma\\[4pt]
\small School of Automation, Central South University,
Changsha 410083, China\\
\small\texttt{shanma.adfa@gmail.com}}

\date{}
\maketitle
\begin{abstract}
In continuous-variable quantum systems, we call two states \emph{isomoment} if all their polynomial
moments exist and agree.
On a finite-dimensional subspace of Schwartz functions, we
define the \emph{moment nullity} as the real dimension of
the kernel of the polynomial moment map on Hermitian matrices.
For a single oscillator, we show that any real subspace of
traceless Hermitian $K\times K$ matrices can be realized as
the kernel of this map on a suitable $K$-dimensional subspace.
For two modes, we construct pure states with $\log_2 K$ ebits
of entanglement that are isomoment with the product of their
marginals.
For a family of entangled two-packet states, we determine
the largest open ball centred at the origin on which a
separable state can reproduce the Weyl characteristic function.
All constructed states have finite mean energy.
\end{abstract}

\section{Introduction}
In continuous-variable quantum systems, can quadrature moments of all orders distinguish an entangled state from a separable state? 
Entanglement criteria based on covariance matrices were developed in, e.g.,  Refs.~\cite{DGCZ00:prl,S00:prl}. For Gaussian states, the first and second moments uniquely determine the state and its entanglement properties \cite{weedbrook12:rmp}.
Beyond the Gaussian regime, higher moments extend the range of entanglement tests \cite{SV05:prl,MPHH09:pra}.
Nevertheless, we show that even the complete set of polynomial moments may fail to distinguish a pure entangled state from the product of its marginals.

The distinction is between a quadrature distribution and its moments.
For two smooth packets with disjoint compact supports, the relative phase affects interference but leaves all polynomial moments unchanged \cite{APP69:IJTP,SLC18:PLA}.
Bounded periodic functions of quadrature outcomes can reveal such coherence \cite{GH11:prl,GH13:pra}.
Moment uniqueness holds for positive analytic Schwartz operators under a growth condition \cite{KKW15:arxiv}.
The states constructed in this paper have Schwartz wave functions or are finite mixtures of such states. We impose no analytic growth condition.

We fix the observables and vary the subspace supporting the state.
In finite-dimensional tomography, the orthogonal complement of the measured operator space describes the undetermined directions \cite{HMW13:cmp,TRH13:arxiv}.
One of our main results (Theorem~\ref{universal}) realizes any prescribed space of traceless Hermitian directions as the kernel of the polynomial moment map on one oscillator.
The construction combines a basis of positive operators
\cite{HMW13:cmp} with translated arrays of wave packets. 
For the resulting embedding, the first $r-1$ positive-order position moments suffice to determine all polynomial moments, where $r$ is the moment rank.

The paper is structured as follows. Section~\ref{def-moment} defines the concepts of moment nullity and isomoment states. Section~\ref{packets} determines the largest ball on which a separable state can match the characteristic function of an entangled two-packet state.
Section~\ref{arrays} constructs arrays on which every polynomial compresses to a scalar and relates them to a finite-energy oscillator encoding.
We use these arrays to obtain factorized moments in Section~\ref{paired-section} and to realize prescribed moment spaces in Section~\ref{realize}.

\section{Moment nullity and isomoment states} \label{def-moment}
Let $\hat R=(\hat x_1,\hat p_1,\ldots,\hat x_n,\hat p_n)^{\rm T}$ with
$[\hat x_j,\hat p_k]=\ii\delta_{jk}$ and $\hbar=1$.
We work on a $K$-dimensional subspace $\mathcal C$ of the Schwartz space $\mathscr S(\R^n)\subset L^2(\R^n)$, with $1\le K<\infty$.
The Schwartz space is invariant under all polynomial differential operators. Thus every state supported on $\mathcal C$ has finite moments of all orders and finite mean energy for $H=\frac12\sum_j(\hat x_j^2+\hat p_j^2)$. 

Let $\mathcal P$ be the real space of formally Hermitian polynomials in $\hat R$, including $I$.
The commutation relations reduce these polynomials to real linear combinations of symmetrically ordered monomials.
Polarization of $(\xi^{\rm T}\hat R)^m$, $\xi\in\R^{2n}$, recovers the monomials.
Thus the moments of all real linear combinations of the quadratures determine all polynomial expectations. For several modes this includes joint data, since the local terms in each combination commute across modes.
We write $\rho\sim\sigma$ and call the states \emph{isomoment} if $\av P_\rho$ and $\av P_\sigma$ exist and agree for every $P\in\mathcal P$.

Let $\Pi$ be the orthogonal projection onto $\mathcal C$ and write $P_{\mathcal C}=\Pi P|_{\mathcal C}$.
We define the \emph{moment space} and \emph{moment map} by
\begin{equation}\label{map}
 \mathcal V(\mathcal C)=\{P_{\mathcal C}:P\in\mathcal P\},\qquad
 [\mathcal T_{\mathcal C}(X)](P)=\tr(XP_{\mathcal C}),
 \quad X\in\operatorname{Herm}(\mathcal C).
\end{equation}
Here \(\operatorname{Herm}(\mathcal C)\) denotes the real vector space of Hermitian operators on \(\mathcal C\). With respect to the real inner product $\tr(XY)$ on \(\operatorname{Herm}(\mathcal C)\), we define the \emph{moment kernel} and the \emph{moment nullity}, respectively, by
\[
 \mathcal N(\mathcal C)=\ker\mathcal T_{\mathcal C}=\mathcal V(\mathcal C)^\perp,
 \qquad
 \mathcal M(\mathcal C)=\dim_{\R}\mathcal N(\mathcal C)=K^2-\dim_{\R}\mathcal V(\mathcal C).
\]
The \emph{moment rank} is $\mathcal R(\mathcal C)=\dim_{\R}\mathcal V(\mathcal C)$.
Let $\mathcal S(\mathcal C)$ denote the density operators supported on $\mathcal C$. For $\rho\in\mathcal S(\mathcal C)$ define
$\mathcal F_{\mathcal C}(\rho)=\{\sigma\in\mathcal S(\mathcal C):\sigma\sim\rho\}$.

The following result builds on the tomography criterion
of Ref.~\cite{HMW13:cmp} and extends it to polynomial moments. 
\begin{thm}\label{basic}
For $\rho,\sigma\in\mathcal S(\mathcal C)$, $\rho\sim\sigma$ if and only if $\rho-\sigma\in\mathcal N(\mathcal C)$. Moreover,
\begin{equation}\label{aff}
 \mathcal M(\mathcal C)=\max_{\rho\in\mathcal S(\mathcal C)}
 \dim_{\rm aff}\mathcal F_{\mathcal C}(\rho).
\end{equation}
Every state of full rank on $\mathcal C$ attains the maximum. The moment nullity satisfies $0\le \mathcal M(\mathcal C)\le K^2-1$. It is zero exactly when the moments determine every state on $\mathcal C$. It is maximal exactly when all states on $\mathcal C$ are isomoment.
\end{thm}
\begin{proof}
The first assertion follows by subtracting the two functionals in \eqref{map}. Hence
\[
 \mathcal F_{\mathcal C}(\rho)=
 (\rho+\mathcal N(\mathcal C))\cap\mathcal S(\mathcal C).
\]
Its affine dimension is at most $\mathcal M$. Every $X\in\mathcal N$ is traceless because $I_{\mathcal C}\in\mathcal V$. If $\rho$ has smallest eigenvalue $\lambda>0$ on $\mathcal C$, then $\rho+X$ is a state for every such $X$ of operator norm less than $\lambda$. This relative neighbourhood proves equality in \eqref{aff}.

The identity gives $\dim\mathcal V\geq1$. At zero nullity each family is a singleton, and conversely by \eqref{aff}. At maximal nullity $\mathcal V=\R I_{\mathcal C}$. Conversely, a Hermitian operator with constant expectation on all unit vectors is scalar, so equality of all moments for all states forces this form.
\end{proof}

Two properties are worth noting here. First, for any Gaussian unitary $U$,
\begin{equation}\label{gauss}
 \mathcal M(U\mathcal C)=\mathcal M(\mathcal C).
\end{equation}
Indeed, a Gaussian unitary preserves the Schwartz space, and conjugation by $U$ makes an invertible affine substitution in the canonical operators and maps $\mathcal P$ onto itself. Secondly, for two independent groups of modes, let $m_j=\mathcal M(\mathcal C_j)$ and $K_j=\dim\mathcal C_j$. Then
\begin{align}
 \mathcal M(\mathcal C_A\otimes\mathcal C_B)
 &=K_A^2m_B+K_B^2m_A-m_A m_B.\label{prod}
\end{align}
Joint symmetrically ordered monomials factor into local ones. Hence $\mathcal V(\mathcal C_A\otimes\mathcal C_B)=\mathcal V(\mathcal C_A)\otimes_{\R}\mathcal V(\mathcal C_B)$ under the matrix tensor product. Multiplying the ranks and subtracting from $K_A^2K_B^2$ gives~\eqref{prod}.

\section{Isomoment two-packet states and entanglement detection}\label{packets}
Fix $w>0$. Let $f$ be a real, even, normalized smooth function supported on $[-w/2,w/2]$ and strictly positive in its interior. Put $L(x)=f(x+d/2)$ and $R(x)=f(x-d/2)$, where $d>w$. For example, one may take
\begin{equation}\label{bump}
 f(x)=
 \begin{cases}
 c_w\exp[-1/(1-4x^2/w^2)],& |x|<w/2,\\
 0,& |x|\geq w/2 .
 \end{cases}
\end{equation}
The symbols $L$ and $R$ refer to packets in the position quadrature of each mode. Consider
\[
 \mathcal C=\operatorname{span}\{\ket{LL},\ket{RR}\}.
\]
Multiplication by $x$ and differentiation do not enlarge the support of a smooth function. Hence every compressed polynomial is diagonal in this basis. The identity and $\hat x_A$ distinguish the two diagonal entries, so that $\mathcal M=4-2=2$.

Fixing both populations at $1/2$ gives the following family of two-packet states: 
\begin{equation}\label{rho}
 \rho(z)=
 \begin{pmatrix}1/2&z\\ \overline z&1/2\end{pmatrix},
 \qquad |z|\leq1/2.
\end{equation}
All these states are isomoment. In contrast, within $\mathcal C$ the mean $\av{\hat x_A}=-d/2$ determines $\ket{LL}\bra{LL}$ uniquely. It forces the $RR$ population to vanish, so positivity forces the coherence to vanish as well.

In the four-dimensional product basis of real packets, $\rho(z)^{T_B}$ has eigenvalues $1/2,1/2,|z|,-|z|$.
Thus only $\rho(0)$ is separable, and $|z|=1/2$ gives a pure state with one ebit.
Transposition in the position representation reverses products on $B$ and sends $\hat p_B$ to $-\hat p_B$. Hence for every complex polynomial $Q$,
\[
 \tr[\rho(z)^{T_B}Q^\dagger Q]
 =\tr[\rho(0)^{T_B}Q^\dagger Q]\ge0.
\]
In particular, for any finite list of polynomials $Q_i$, the matrix with entries $\tr[\rho(z)^{T_B}Q_i^\dagger Q_j]$ is positive semidefinite. Thus positivity of all such matrices does not imply positivity of the partial transpose under the sole assumption that all moments exist.

By the binomial identity, the one-mode vacuum projector
admits the normally ordered expansion
$\sum_{m\geq0}(-1)^m(\hat a^\dagger)^m\hat a^m/m!$
on finite Fock superpositions (see also Ref.~\cite{SV05:prl}).
For a normalized, smooth, compactly supported wave function
$\psi$, formally taking the expectation term by term would give
$\sum_{m\geq0}(-1)^m\|\hat a^m\psi\|_2^2/m!$,
where $\hat a=(x+\partial_x)/\sqrt{2}$.
In fact the terms are unbounded.
Otherwise $g=e^{x^2/2}\psi$ would satisfy
\[
 \|g^{(m)}\|_2=2^{m/2}\|e^{x^2/2}\hat a^m\psi\|_2
 \le C\,2^{m/2}\sqrt{m!}
\]
with $C$ independent of $m$, since $\hat a^m\psi$ is supported in $\operatorname{supp}\psi$.
Choose an interval $[\alpha,\alpha+\ell]$ containing this support in its interior. All derivatives of $g$ vanish at $\alpha$. Taylor's integral formula and Cauchy--Schwarz give, for $m\ge1$,
\[
 \|g\|_\infty\le\frac{\ell^{m-1/2}}{(m-1)!}\|g^{(m)}\|_2
 \le \frac{C}{\sqrt\ell}\frac{m(\sqrt 2\,\ell)^m}{\sqrt{m!}}\longrightarrow0.
\]

This contradicts $\psi\ne0$. The same divergence occurs for the marginal of $\rho(z)$, since the unsigned terms are averages of nonnegative terms for $L$ and $R$.
Thus finiteness of every moment does not justify the exchange of the trace and the series.

Subspaces with the same moment nullity can have different entanglement properties. On $\operatorname{span}\{\ket{LL},\ket{RL}\}$ the nullity is also two, yet every state is a product state. The moments of $\rho$ admit a separable state on $\mathcal C$ exactly when
\begin{equation}
 (\rho+\mathcal N(\mathcal C))\cap\sep_{\mathcal C}\ne\varnothing,
\end{equation}
where $\sep_{\mathcal C}$ denotes separable states supported on $\mathcal C$.

For each mode take $S=\sin(\pi\hat x/d)$ and $T=\cos(d\hat p)$. Translation by $\pm d$ changes the sign of $S$, whence $ST+TS=0$. Both norms are at most one. For real $a,b$, $(aS+bT)^2=a^2S^2+b^2T^2\leq(a^2+b^2)I$. Taking $(a,b)=(\av S,\av T)$ and using nonnegativity of the variance gives $\av S^2+\av T^2\leq1$. Applying the Cauchy--Schwarz inequality to product states and using convexity and continuity gives, for all separable states,
\begin{equation}\label{wit}
 \av{S_A S_B}+\av{T_A T_B}\leq1.
\end{equation}
Write $m=\int f(x)^2\cos(\pi x/d)\,\dd x$. The packet matrices of $S$ and $T$ are respectively $\operatorname{diag}(-m,m)$ and one half the exchange matrix. For $\rho(z)$ the left hand side is $m^2+\operatorname{Re}(z)/2$. In particular, $d\geq3w$ gives $m>\sqrt{3}/2$, so $\rho(1/2)$ violates~\eqref{wit}.
Both terms can be estimated by applying the bounded functions directly to joint position and joint momentum outcomes, respectively.

For $u,v\in\R^2$, define the Weyl operator $W(u,v)=\exp[\ii(u\cdot\hat x+v\cdot\hat p)]$ and the Weyl characteristic function of a state $\tau$ by $\chi_\tau(u,v)=\tr[\tau W(u,v)]$.  Let $B_s$ be the open ball $\|u\|^2+\|v\|^2<s^2$. For an entangled state define
\begin{equation}\label{eir}
 \rad(\rho)=\sup\{s\geq0:\exists\,\sigma\in\sep,\
 \chi_\rho|_{B_s}=\chi_\sigma|_{B_s}\}.
\end{equation}
Here $\sep$ is the trace-norm closed convex hull of product states on the full two-mode space. One separable state must reproduce all values on $B_s$. The radius depends on the chosen quadrature units.

\begin{thm}\label{gap}
For $\rho(z)$ in~\eqref{rho} with $0<|z|\le1/2$, the radius in~\eqref{eir} is $\rad(\rho(z))=\sqrt{2}(d-w)$.
\end{thm}
\begin{proof}
Put $b=d-w$. By the translation formula
\[
 [W(u,v)\psi](x)=e^{\ii u\cdot(x+v/2)}\psi(x+v),
\]
a coherence between the two squares of support cannot contribute if either $|v_A|<b$ or $|v_B|<b$. At least one of these inequalities holds throughout $B_{\sqrt2 b}$. Thus the separable state $\rho(0)$ attains this radius.

Suppose a separable state $\sigma$ agrees on $B_s$ with $s>\sqrt{2}b$. Its position distribution must coincide with that of $\rho(z)$. Indeed, let $a=(d+w)/2$. For either position coordinate $X$ and each integer $k\geq1$, the two expectations of $[2\sin(tX/2)/t]^{2k}$ agree for $0<k|t|<s$, since the trigonometric polynomial uses only frequencies $jt$ with $|j|\leq k$. Since $|2\sin(tX/2)/t|\le |X|$, the expectation for $\rho(z)$ is bounded by $a^{2k}$ uniformly in $t$. Fatou's lemma for $\sigma$ as $t\to0$ gives $\av{X^{2k}}_\sigma\leq a^{2k}$. For $\epsilon>0$ the probability of $|X|>a+\epsilon$ is thus at most $[a/(a+\epsilon)]^{2k}$. Taking $k\to\infty$ confines both coordinates to $[-a,a]$. The position characteristic functions are now entire and agree near zero, so the distributions agree.

Write $Q_L=I_L\times I_L$ and $Q_R=I_R\times I_R$ for the two squares, where $I_L,I_R$ are the packet intervals. Every separable state admits an integral representation
as a probability mixture of pure product states
\cite{HSW05:arxiv}. The probability outside $Q_L\cup Q_R$ is an average of nonnegative probabilities and equals zero. Almost every vector in this representation must be supported in one square alone. A product distribution occupying both would assign positive probability to a forbidden cross rectangle.

Fix $\|v\|<s$. For either state $\tau$, take a pure-state ensemble $\mu_\tau$, using the product ensemble for $\sigma$. Then
\[
 e^{-\ii u\cdot v/2}\chi_\tau(u,v)
 =\int e^{\ii u\cdot x} F_v^\tau(x)\,\dd x,\qquad
 F_v^\tau(x)=\int\overline{\psi(x)}\psi(x+v)\,\dd\mu_\tau(\psi).
\]
The integral defining $F_v^\tau$ is taken in $L^1$. The map $\psi\mapsto\overline\psi\,\psi(\cdot+v)$ is continuous from $L^2$ to $L^1$ and takes unit vectors to functions of $L^1$ norm at most one by Cauchy--Schwarz. Almost every vector is supported in $Q_L\cup Q_R$, so $F_v^\tau$ has compact support.
Analyticity extends equality from the open disc $\|u\|^2<s^2-\|v\|^2$ to all real $u$.
Fourier uniqueness gives $F_v^\sigma=F_v^{\rho(z)}$ almost everywhere.

Choose $v=(t,t)$ with $b<t<\min(d,s/\sqrt2)$.
The interior of $Q_L\cap(Q_R-v)$ has area $(t-b)^2>0$.
There $F_v^\sigma=0$ almost everywhere because almost every product vector occupies only one square, whereas
\[
 F_v^{\rho(z)}(x)=\overline z\,L(x_A)L(x_B)R(x_A+t)R(x_B+t)\ne0 .
\]
This contradiction proves the upper bound.
\end{proof}

\section{Isomoment states of a single oscillator}\label{arrays}
We now construct subspaces on which neither populations nor coherences can be distinguished by polynomial moments. 
As in Gottesman--Kitaev--Preskill (GKP) encodings \cite{GKP01:pra,SDG24:prx}, each basis vector occupies one residue class of a lattice.
We choose weights that give all $K$ classes the same moments.

For lattice spacing $L>w$, set $f_n(x)=f(x-nL)$, $n\in\mathbb Z$. Fix $K\geq2$. On the circle choose a real even smooth function $h$, positive on $(-a,a)$ and zero outside this interval modulo $2\pi$, with $0<a\leq\pi/K$. Define
\begin{align}
 c_n&=\frac1{2\pi}\int_{-\pi}^{\pi}h(t)e^{-\ii nt}\,\dd t,
 &p_n&=\frac{|c_n|^2}{\sum_m|c_m|^2}.\label{weights}
\end{align}
For $j=0,\ldots,K-1$ put
\begin{equation}\label{code}
 \ket{j_L}=\sqrt K
 \sum_{n\equiv j\ (\mathrm{mod}\ K)}\sqrt{p_n}\ket{f_n}.
\end{equation}

\begin{thm}\label{hide}
The vectors~\eqref{code} are orthonormal Schwartz functions. Their span $\mathcal C$ satisfies $\mathcal M(\mathcal C)=K^2-1$.
\end{thm}
\begin{proof}
The weights decrease faster than any inverse power, as do their square roots, by repeated integration by parts in \eqref{weights}. Since at most one translated packet is nonzero at each point, the same decay holds for every derivative of each vector. The periodic autocorrelation is
\begin{equation}\label{auto}
 F(t)=\sum_n p_ne^{\ii nt}
 =\frac{\int_{-\pi}^{\pi}h(y)h(y+t)\,\dd y}
 {\int_{-\pi}^{\pi}h(y)^2\,\dd y}.
\end{equation}
At each $2\pi l/K$, $1\leq l<K$, the two supports have disjoint interiors. All derivatives of $F$ vanish there, even when $a=\pi/K$, since differentiation of the second factor does not enlarge its support. To see why this makes the moments equal, write
\[
 K\,\mathbf 1_{n\equiv j\bmod K}
 =\sum_{l=0}^{K-1}e^{2\pi\ii l(n-j)/K}.
\]
Multiply by $p_n n^m$ and sum over $n$. The rapid decay justifies termwise differentiation of $F$. Each $l\ne0$ term contains $F^{(m)}(2\pi l/K)=0$, leaving, for every integer $m\geq0$,
\begin{equation}\label{filter}
 K\sum_{n\equiv j\ (\mathrm{mod}\ K)}p_n n^m
 =\sum_n p_n n^m.
\end{equation}
For $m=0$ this gives normalization. Orthogonality follows from the disjoint supports. For any polynomial $P$,
\[
 \bra{f_n}P\ket{f_n}=
 \bra{f}P(\hat x+nL,\hat p)\ket{f}
\]
is a polynomial in $n$, while all matrix elements between distinct packets vanish. Eq.~\eqref{filter} shows that $P_{\mathcal C}$ is a scalar multiple of $I_{\mathcal C}$. Theorem~\ref{basic} completes the proof.
\end{proof}

Although all basis states have identical polynomial moments, a single position measurement distinguishes them perfectly because their supports are disjoint. We now show that the particular finite-energy GKP construction of Ref.~\cite{MMY26:nc}
also yields scalar compression of every polynomial for $K=2$. 
Set $c=\sqrt\pi$ and $0<s<c/2$. Up to normalization, the cell profile at $x=cn+y$ is
$ g_n(y)=f^s(y)\,\widetilde f^{\,s}(cn+y/2)$,
where $f^s$ is a real, even, smooth bump function supported on $[-s,s]$ and $\widetilde f^{\,s}(\nu)=(2\pi)^{-1/2}\int f^s(y)e^{-\ii\nu y}\,\dd y$. The even and odd cells carry the two logical amplitudes. Unlike \eqref{code}, this expression allows the Fourier envelope to vary across a packet.

For a polynomial $P$ put $g(t,y)=f^s(y)\widetilde f^{\,s}(t+y/2)$ and
\[
 H_P(t)=\int \overline{g(t,y)}\,
 P(t+y,-\ii\partial_y)g(t,y)\,\dd y .
\]
As a function of $t$, $g$ is Schwartz with Fourier support in $[-s,s]$. The same support bound holds after multiplication by a polynomial in $t,y$ and differentiation in $y$. Taking the product with $\overline g$ thus gives $H_P$ Fourier support in $[-2s,2s]$. The $y$ integral preserves this bound because $|y|\leq s$. With $\widehat H(\nu)=\int H(t)e^{-\ii\nu t}\dd t$, Poisson summation gives
\[
 \sum_{n\in\mathbb Z}(-1)^n H_P(cn)
 =\frac1c\sum_{m\in\mathbb Z}
 \widehat H_P((2m+1)\pi/c)=0,
\]
since $2s<\pi/c$. Thus the even and odd diagonal sums agree, including for $P=I$, and disjoint cells give zero off-diagonal elements.
The common packet shape in~\eqref{code} allows us to interleave translated arrays for arbitrary $K$ in Section~\ref{realize}.

\section{Isomoment pairs and entanglement}\label{paired-section}
For $\rho(z)$ the covariance of the two positions is $d^2/4$.
We now seek an entangled state $\rho$ whose polynomial moments factorize across its two modes, with marginals $\rho_A$ and $\rho_B$ satisfying
\begin{equation}\label{factor}
 \av{P_A P_B}_\rho=\av{P_A}_{\rho_A}\av{P_B}_{\rho_B}
\end{equation}
for all local Hermitian polynomials $P_A,P_B$.
Since these products span the joint polynomial space, this is equivalent to $\rho\sim\rho_A\otimes\rho_B$ and is invariant under local Gaussian unitaries.

Take identical arrays~\eqref{code} in the two modes and set
\begin{equation}\label{paired}
 \boxed{\ket{\Psi_K}=
 \frac{1}{\sqrt K}\sum_{j=0}^{K-1}
 \ket{j_L}_A\ket{j_L}_B,\quad K\geq2.}
\end{equation}
For an explicit example at each $K$, take \eqref{bump} with $w=1$, set $L=2$, and extend $h(t)=f(Kt/(2\pi))$ from $[-\pi,\pi]$ periodically. Its support in this interval is $[-\pi/K,\pi/K]$.

The trace distances below follow from the Schmidt decomposition. For a related result on the trace distance of entanglement, see \cite{CGJLP16:pra}.  
\begin{thm}\label{paired-thm}
Let $\rho=\ket{\Psi_K}\bra{\Psi_K}$. This state has finite mean energy and $\log_2 K$ ebits of entanglement. It is isomoment with $\rho_A\otimes\rho_B$. With $D(\rho,\tau)=\|\rho-\tau\|_1/2$,
\begin{align}
 D(\rho,\rho_A\otimes\rho_B)&=1-K^{-2},\label{paired-product}\\
 \min_{\sigma\in\sep}D(\rho,\sigma)&=1-K^{-1}.\label{paired-sep}
\end{align}
The minimization is over all separable states on the full two-mode Hilbert space.
\end{thm}
\begin{proof}
Theorem~\ref{hide} gives orthonormal Schwartz vectors, so \eqref{paired} is a Schmidt decomposition and the mean energy is finite for each $K$, with no uniform energy bound assumed. Let $\Pi$ project onto the local array space $\mathcal C$. Both marginals equal $\Pi/K$ on their respective modes. Each therefore has entropy $\log_2 K$ bits. By Theorem~\ref{hide},
\[
 \bra{j_L}P\ket{k_L}=c(P)\delta_{jk},
 \qquad c(P)=K^{-1}\tr(P_{\mathcal C}).
\]
Inserting these matrix elements in \eqref{paired} gives $c(P_A)c(P_B)$ for the joint expectation, proving \eqref{factor}.

The product of the marginals is uniform on a space of dimension $K^2$ containing $\ket{\Psi_K}$. Subtracting it from $\rho$ gives one eigenvalue $1-K^{-2}$ and $K^2-1$ eigenvalues $-K^{-2}$ on this space. This proves \eqref{paired-product}.

For any normalized product vector $\ket{u}\ket{v}$, the Cauchy--Schwarz inequality gives
\[
 |\langle u,v|\Psi_K\rangle|^2
 \leq K^{-1}\av{\Pi}_u\av{\Pi}_v\leq K^{-1}.
\]
By convexity and continuity, $\tr(\rho\sigma)\leq 1/K$ for every separable $\sigma$. The binary measurement with effects $\rho$ and $I-\rho$ therefore gives $D(\rho,\sigma)\geq1-1/K$. Equality holds for the separable mixture
\begin{equation}\label{mix}
 \sigma_*=\frac1K\sum_{j=0}^{K-1}
 \ket{j_L j_L}\bra{j_L j_L}.
\end{equation}
Indeed, this mixture is uniform on the $K$-dimensional span of the paired vectors. The eigenvalue calculation above now applies with $K$ in place of $K^2$.
\end{proof}

The three states $\rho$, $\sigma_*$ and $\rho_A\otimes\rho_B$ have identical polynomial data by Theorem~\ref{hide} and \eqref{prod}. Their quantum mutual informations, in bits, are respectively
\[
 2\log_2 K,\qquad \log_2 K,\qquad 0.
\]
Indeed, their marginal entropies are all $\log_2 K$, whereas their joint entropies are $0$, $\log_2 K$ and $2\log_2 K$. Thus the same moments are compatible with entanglement, purely classical correlations and complete independence.

Assign a position in the packet centred at $nL$ the label $j=n\bmod K$. The packet intervals are disjoint and their union has probability one for the states considered here. If the two labels are $J_A,J_B$, then
\[
 \Pr(J_A=J_B)=
 \begin{cases}
 1 & \text{for }\rho\text{ and }\sigma_*,\\
 1/K & \text{for }\rho_A\otimes\rho_B .
 \end{cases}
\]
The label test statistically distinguishes the paired states from the product of their marginals, although it cannot distinguish $\rho$ from $\sigma_*$. By Theorem~\ref{paired-thm} and its proof, $\bra{\Psi_K}\tau\ket{\Psi_K}>1/K$ certifies entanglement in any two-mode state $\tau$.

\section{Realizing a prescribed moment space}\label{realize}
Every real subspace of traceless Hermitian matrices has an orthogonal complement containing $I$. Realizing each such complement as a moment space therefore realizes every admissible kernel.

\begin{thm}\label{universal}
Let $\mathcal W$ be a real subspace of Hermitian $K\times K$ matrices containing $I$, with $K\geq2$ and $r=\dim_{\R}\mathcal W$. There is an isometry $V:\mathbb C^K\to L^2(\R)$ with range in $\mathscr S(\R)$ such that
\begin{equation}\label{realization}
 \begin{aligned}
 \{V^\dagger P V:P\in\mathcal P\}
 &=\mathcal W\\
 &=\operatorname{span}_{\R}\{V^\dagger\hat x^m V:0\leq m<r\}.
 \end{aligned}
\end{equation}
In particular every integer from $0$ to $K^2-1$ occurs as a single-mode moment nullity.
\end{thm}
\begin{proof}
We adapt the finite measurement construction of
Ref.~\cite{HMW13:cmp} to the real vector space of
Hermitian matrices. Choose a basis $I,A_1,\ldots,A_{r-1}$ of $\mathcal W$. For $\epsilon>0$ put
\[
 E_j=I/r+\epsilon A_j\quad(j<r),\qquad
 E_r=I/r-\epsilon\sum_{j<r}A_j ,
\]
where the indices start at one. For small enough $\epsilon$ these matrices are positive definite. They sum to $I$ and span $\mathcal W$, so they form a basis. For $r=1$ use $E_1=I$.

Take the array~\eqref{code} with $w<L/r$. Let $V_1$ send the standard basis of $\C^K$ to the array vectors in~\eqref{code}. For $1\le j\le r$, set $s_j=(j-1)L/r$ and $(V_j\xi)(x)=(V_1\xi)(x-s_j)$. Different arrays have disjoint supports, including across consecutive periods. Polynomial operators do not enlarge these supports. By Theorem~\ref{hide} and translation,
\[
 V_i^\dagger P V_j=\delta_{ij} b_j(P)I
\]
with real $b_j(P)$. The map $V=\sum_j V_j\sqrt{E_j}$ therefore satisfies $V^\dagger V=I$ and
\begin{equation}\label{compress}
 V^\dagger PV=\sum_j b_j(P)E_j\in\mathcal W .
\end{equation}

Set $\mu_k=b_1(\hat x^k)$, so $\mu_0=1$.
Translation replaces $\hat x$ by $\hat x+s_j$. Thus
\[
b_j(\hat x^m)=\sum_{k=0}^m
\binom{m}{k}s_j^{m-k}\mu_k.
\]
This is a monic polynomial in $s_j$ of degree $m$.
Hence the determinant of the matrix with rows
$m=0,\ldots,r-1$ and columns $j=1,\ldots,r$ is
\[
\prod_{i<j}(s_j-s_i)\ne0.
\]
Eq.~\eqref{compress} now shows that these
$r$ compressions span $W$. Choosing $r$ between $1$ and $K^2$ proves the nullity assertion.
\end{proof}

\section{Conclusion}
We have introduced \emph{isomoment} states and \emph{moment
nullity} to study the limitations of polynomial moments in
distinguishing quantum states.
Any real subspace of traceless Hermitian matrices can be
realized as a single-mode moment kernel.
We have also constructed finite-energy two-mode pure states
with arbitrarily large entanglement that are isomoment with
the product of their marginals.
Furthermore, for a family of entangled two-packet states,
we have determined the exact radius of the largest open ball centred at the origin on which
a separable state can reproduce the Weyl characteristic
function.
Moment nullity may provide a useful framework for studying quantum
tomography, entanglement detection, and bosonic quantum
error correction.

\section*{Declaration of AI Use}
The author conceived the research ideas and developed the mathematical framework. Generative AI tools were used to assist in checking and refining mathematical statements and proofs, as well as in editing the manuscript. The author takes full responsibility for the content of this article.


\begin{thebibliography}{10}

\bibitem{DGCZ00:prl}
L.~M. Duan, G.~Giedke, J.~I. Cirac, and P.~Zoller.
\newblock Inseparability criterion for continuous variable systems.
\newblock {\em Phys. Rev. Lett.}, 84:2722, 2000.

\bibitem{S00:prl}
R.~Simon.
\newblock {P}eres-{H}orodecki separability criterion for continuous variable
  systems.
\newblock {\em Phys. Rev. Lett.}, 84:2726--2729, 2000.

\bibitem{weedbrook12:rmp}
C.~Weedbrook, S.~Pirandola, R.~Garc\'ia-Patr\'on, N.~J. Cerf, T.~C. Ralph,
  J.~H. Shapiro, and S.~Lloyd.
\newblock {G}aussian quantum information.
\newblock {\em Rev. Mod. Phys.}, 84:621--669, 2012.

\bibitem{SV05:prl}
E.~Shchukin and W.~Vogel.
\newblock Inseparability criteria for continuous bipartite quantum states.
\newblock {\em Phys. Rev. Lett.}, 95:230502, 2005.
\newblock Erratum in: \textit{Phys. Rev. Lett.}, 96, 129902 (2006).

\bibitem{MPHH09:pra}
A.~Miranowicz, M.~Piani, P.~Horodecki, and R.~Horodecki.
\newblock Inseparability criteria based on matrices of moments.
\newblock {\em Phys. Rev. A}, 80:052303, 2009.

\bibitem{APP69:IJTP}
Y.~Aharonov, H.~Pendleton, and A.~Petersen.
\newblock Modular variables in quantum theory.
\newblock {\em International Journal of Theoretical Physics}, 2:213–230,
  1969.

\bibitem{SLC18:PLA}
R.~Sala Mayato, P.~Loughlin, and L.~Cohen.
\newblock {M}-indeterminate distributions in quantum mechanics and the
  non-overlapping wave function paradox.
\newblock {\em Physics Letters A}, 382:2914--2921, 2018.

\bibitem{GH11:prl}
C.~Gneiting and K.~Hornberger.
\newblock Detecting entanglement in spatial interference.
\newblock {\em Phys. Rev. Lett.}, 106:210501, 2011.

\bibitem{GH13:pra}
C.~Gneiting and K.~Hornberger.
\newblock Nonlocal {Young} tests with {Einstein-Podolsky-Rosen-correlated}
  particle pairs.
\newblock {\em Phys. Rev. A}, 88:013610, 2013.

\bibitem{KKW15:arxiv}
M.~Keyl, J.~Kiukas, and R.~F. Werner.
\newblock {S}chwartz operators, 2015.
\newblock arXiv:1503.04086.

\bibitem{HMW13:cmp}
T.~Heinosaari, L.~Mazzarella, and M.~M. Wolf.
\newblock Quantum tomography under prior information.
\newblock {\em Communications in Mathematical Physics}, 318:355–374, 2013.

\bibitem{TRH13:arxiv}
Y.S. Teo, J.~\v{R}eh\'a\v{c}ek, and Z.~Hradil.
\newblock Informationally incomplete quantum tomography, 2013.
\newblock arXiv:1309.2906.

\bibitem{HSW05:arxiv}
A.~S. Holevo, M.~E. Shirokov, and R.~F. Werner.
\newblock Separability and entanglement-breaking in infinite dimensions, 2005.
\newblock arXiv:quant-ph/0504204.

\bibitem{GKP01:pra}
D.~Gottesman, A.~Kitaev, and J.~Preskill.
\newblock Encoding a qubit in an oscillator.
\newblock {\em Phys. Rev. A}, 64:012310, 2001.

\bibitem{SDG24:prx}
M.~H. Shaw, A.~C. Doherty, and A.~L. Grimsmo.
\newblock Stabilizer subsystem decompositions for single- and multimode
  {Gottesman-Kitaev-Preskill} codes.
\newblock {\em PRX QUANTUM}, 5:010331, 2024.

\bibitem{MMY26:nc}
T.~Matsuura, N.~C. Menicucci, and H.~Yamasaki.
\newblock Continuous-variable fault-tolerant quantum computation under general
  noise.
\newblock {\em Nature Communications}, 17:1709, 2026.

\bibitem{CGJLP16:pra}
J.~Chen, S.~Grogan, N.~Johnston, C.-K. Li, and S.~Plosker.
\newblock Quantifying the coherence of pure quantum states.
\newblock {\em Phys. Rev. A}, 94:042313, 2016.

\end{thebibliography}
\end{document}